\documentclass[twocolumn,superscriptaddress,longbibliography,aps,prb,floatfix]{revtex4-2}
\usepackage{graphicx}% Include figure files
\usepackage{dcolumn}% Align table columns on decimal point
\usepackage{bm}% bold math
\usepackage{longtable}
\usepackage{tabularx}
\usepackage{multirow}
\usepackage{array}
\usepackage{amsmath}
\usepackage{mathrsfs} 

\usepackage[colorlinks = true,
            linkcolor = blue,
            urlcolor  = blue,
            citecolor = blue,
            anchorcolor = blue]{hyperref}

\begin{document}

\title{Field-Induced N\'{e}el Vector Rotation and Magnon Gap in the \\ Frustrated Antiferromagnet GdIn$_3$}

\author{Dileep Kumar}
\affiliation{Munger University, Munger, Bihar 811201, India}

\author{Shovan Dan}
\email{dan.shovan@gmail.com}
\affiliation{Department of Condensed Matter Physics and Materials Science, Tata Institute of Fundamental Research, Homi Bhabha Road, Colaba, Mumbai 400005, India}

\author{Suman Nandi}
\affiliation{Research Institute for Synchrotron Radiation Science (HiSOR),
Hiroshima University, Higashi-Hiroshima 739-0046, Japan}

\author{Gourav Dwari}
\affiliation{Department of Physics, Indian Institute of Technology Madras, Chennai  600 036, India}

\author{Sudipta Mondal}
\affiliation{K.K.M. College, Jamui (A Constituent Unit of Munger University, Munger), Bihar 811307, India}

\author{Atul Gangwar}
\affiliation{Department of Physics, Indian Institute of Technology (BHU) Varanasi-221005, India}

\author{R. Kulkarni}
\affiliation{Department of Condensed Matter Physics and Materials Science, Tata Institute of Fundamental Research, Homi Bhabha Road, Colaba, Mumbai 400005, India}

\author{Sandip Chatterjee}
\affiliation{Department of Physics, Indian Institute of Technology (BHU) Varanasi-221005, India}

\author{A. Thamizhavel}
\affiliation{Department of Condensed Matter Physics and Materials Science, Tata Institute of Fundamental Research, Homi Bhabha Road, Colaba, Mumbai 400005, India}

\author{Binita Mondal}
\email{binita.monti17@gmail.com}
\affiliation{K.K.M. College, Jamui (A Constituent Unit of Munger University, Munger), Bihar 811307, India}
\affiliation{Rajkiya Mahila Degree Mahavidyalaya, Sonpai, Jamui (A Constituent Unit of Munger University, Munger), Bihar 811305, India}

\date{\today}

\begin{abstract}
We report the synthesis of high-quality GdIn$_3$ single crystals grown by the In-flux method and present a comprehensive investigation of their structural, magnetic, and thermodynamic properties. X-ray diffraction confirms the cubic AuCu$_3$-type structure (space group $Pm\bar{3}m$). DC magnetic susceptibility measured along $\mathbf{B} \parallel [100]$ reveals a sharp cusp at the N\'{e}el temperature $T_{\rm N} \approx 46$~K, confirming long-range antiferromagnetic order. Curie--Weiss analysis yields $\mu_{\rm eff} \approx 7.99\,\mu_{\rm B}$ per Gd$^{3+}$ ion, and a negative Weiss temperature $\theta_{\rm CW} = -105.16$~K, confirming dominant antiferromagnetic exchange.
The molecular-field analysis incorporating competing nearest-, next-nearest-, and third-nearest-neighbor exchange interactions ($J_1$, $J_2$, and $J_3$) provides a consistent phenomenological description of the experimentally determined characteristic magnetic temperatures and the reported C-type antiferromagnetic ground state.
Isothermal magnetization at $T=2$~K exhibits a distinct low-field anomaly near $B_{\rm sf}\approx0.5$~T, consistent with a spin-flop-like transition involving a field-induced
reorientation of the antiferromagnetic sublattice moments. Specific heat measurements display a well-defined $\lambda$-type anomaly at $T_{\rm N}$, with the recovered magnetic entropy approaching $R\ln(2S+1) = R\ln 8$, confirming the full degeneracy lifting of the $S = 7/2$ multiplet. An analysis of the low-temperature magnetic specific heat suggests a finite magnon excitation gap of $\Delta/k_{\rm B}\approx28.45$~K.

\end{abstract}

%\pacs{Valid PACS appear here}
\maketitle

\section{Introduction}
Binary intermetallic compounds of the form \textit{R}T$_3$, where \textit{R} denotes a rare-earth element and T a $3d$ or $4d$ transition metal, represent a structurally and electronically diverse family of materials that has attracted sustained interest in condensed matter physics~\cite{buschow1977,skomski2003}. Depending on the ionic radii ratio and valence electron count of the constituent elements, these compounds adopt a variety of crystal structures, including the cubic AuCu$_3$-type ($Pm\bar{3}m$), the hexagonal PuNi$_3$-type ($R\bar{3}m$), and the rhombohedral or orthorhombic derivatives thereof~\cite{villars1997}. The coexistence of localized $4f$ electrons on the rare-earth sublattice with itinerant $d$-electrons from the transition-metal sublattice generates a rich competition of energy scales: exchange, crystal-electric-field (CEF), spin-orbit coupling, and hybridization, which underpins many of the emergent phenomena observed in these systems.

The magnetic behavior of \textit{R}T$_3$ compounds is predominantly governed by indirect Ruderman–Kittel–Kasuya–Yosida (RKKY) interaction~\cite{ruderman1954,kasuya1956,yosida1957}, in which the localized $4f$ magnetic moments are coupled through the spin polarization of conduction electrons.  In systems where the RKKY interaction competes with Kondo screening or where geometric/exchange frustration is present, unconventional ground states including spin-glass order, quantum criticality, and heavy-fermion behavior can emerge~\cite{coleman2007, stewart1984}. Additionally, CEF effects impose a single-ion anisotropy on the rare-earth moments (for $L \neq 0$), substantially modifying the magnetic anisotropy, Schottky anomalies in the specific heat, and the low-energy excitation spectrum~\cite{hutchings1964,lea1962,petrov2016spin, petrov2024spin}.

Beyond fundamental interest, \textit{R}T$_3$ compounds are relevant for applications in magnetic refrigeration exploiting the magnetocaloric effect~\cite{tishin2003}, in permanent magnet research~\cite{buschow1988}, and as platforms for probing exchange-driven phenomena in spin-orbit-coupled materials.
%%%%%%%%%%%%%%%%%%%%%%%%%%%%%%
\begin{figure*}
	\begin{center}
		\includegraphics[width=0.8\textwidth]{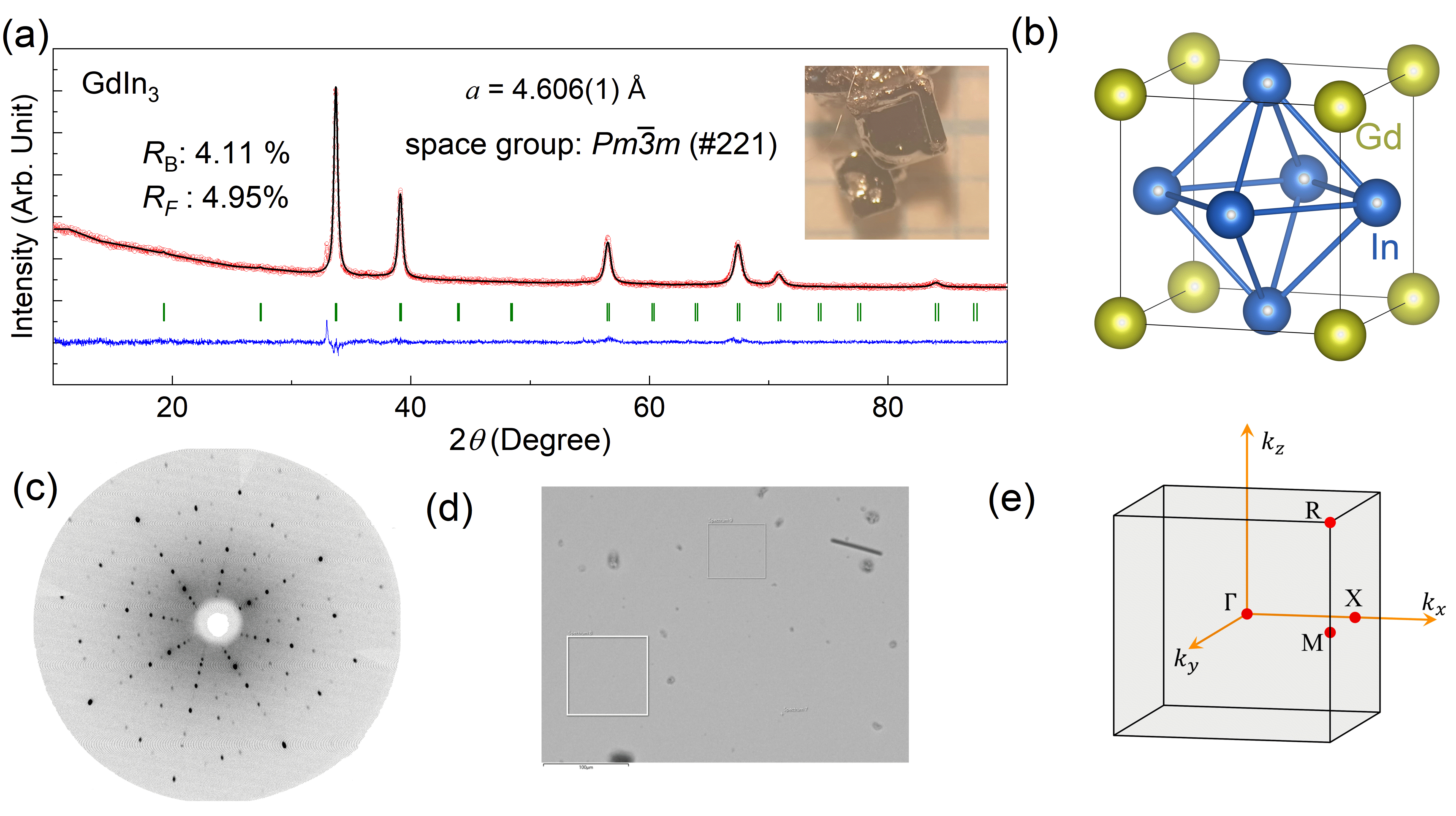}
		\caption{(a) Rietveld refined powder XRD pattern,inset shows the optical photograph of the GdIn$_3$ crystal (b) Crystal structure, (c) back-reflected Laue pattern on the (100) plane (d) SEM image of GdIn$_3$, and (e) Brillouin zone of the simple cubic crystal structure.}
		\label{fgr:XRD}
	\end{center}
\end{figure*}
%%%%%%%%%%%%%%%%%%%%%%%%%%%%%%%
Although indium is a post-transition metal rather than a conventional $3d$ or $4d$ transition metal, the $R$In$_3$ family ($R$ = rare earth) adopts the same cubic AuCu$_3$-type structure as the broader $R$T$_3$ class and exhibits analogous indirect exchange interactions mediated by the In-derived conduction electrons, making it a natural and well-studied extension of this family. GdIn$_3$ therefore constitutes a good experimental realization of a nearly isotropic Heisenberg antiferromagnet in a metallic environment, where the magnetism is predominantly governed by the RKKY interaction. Although the conventional single-ion magnetocrystalline anisotropy is strongly suppressed for Gd$^{3+}$ ($L=0$), weak effective anisotropic interactions may still be present.

Earlier studies on polycrystalline GdIn$_3$ established antiferromagnetic (AFM) ordering below a Néel temperature $T_{\rm N} \approx 46$~K~\cite{kletowski2000high, Silva2016, Malachias2008}, with a paramagnetic effective moment consistent with the free-ion value of Gd$^{3+}$. Neutron diffraction measurements on powder samples identified a C-type AFM structure with propagation vector $\mathbf{k} = (0,\tfrac{1}{2}, \tfrac{1}{2})$~\cite{Malachias2008}. Transport measurements revealed conventional metallic behavior with a clear anomaly at $T_{\rm N}$, attributed to the loss of spin-disorder scattering upon magnetic ordering~\cite{kletowski1992resistivity}. \\
In this work, we present a systematic investigation of the structural, magnetic, thermodynamic, and electronic properties of GdIn$_3$ single crystals. Combined dc susceptibility and isothermal magnetization measurements are used to identify and correlate the spin-flop transition with a field-induced N\'{e}el vector rotation between competing antiferromagnetic configurations. 

Specific heat measurements, analyzed within the molecular-field framework, reproduce the overall magnetic entropy and suggest a finite magnon excitation gap. The latter is discussed in terms of the interplay between competing exchange interactions and weak effective magnetic anisotropy. First-principles electronic structure calculations provide further insight into the  coexistence of localized Gd moments and itinerant conduction electrons.

%%%%%%%%%%%%%%%%%%%%
\begin{figure*}
    \centering
    \includegraphics[width=1\linewidth]{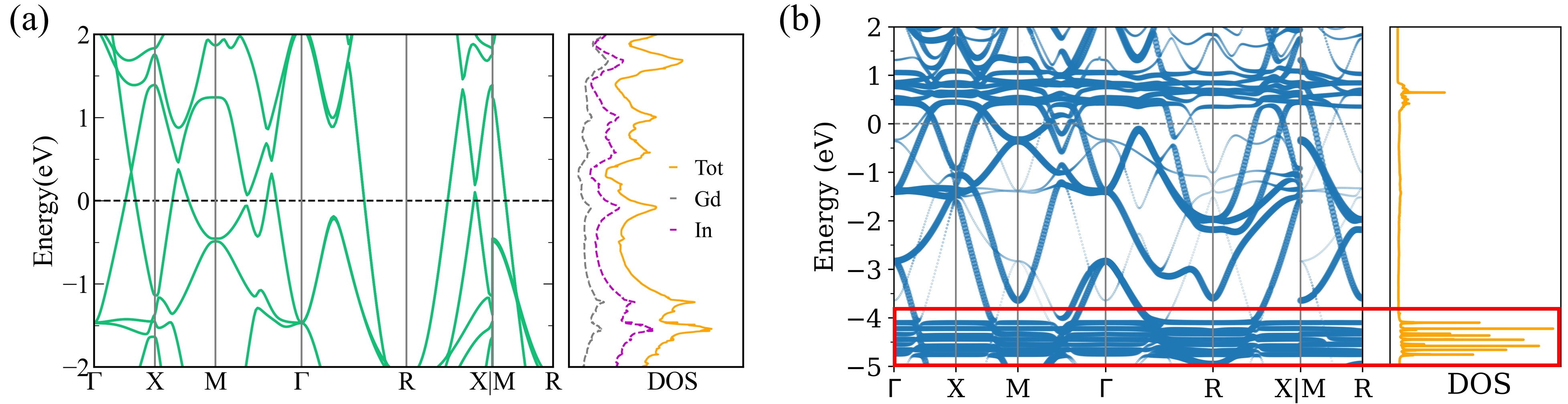}
    \caption{(a) Electronic band structure of the paramagnetic unit cell along with the atom resolved DOS, and (b) electronic band structure of the AFM phase, where the calculated bands are unfolded into the primitive non magnetic Brillouin zone for direct comparison. Red box highlights the occupied Gd 4$f$ states.}
    \label{fig:BandStructure}
\end{figure*}
%%%%%%%%%%%%%%%%%%%%%%%%
\section{Methods}
\subsection{Experimental Details}
Single crystals of GdIn$_3$ were synthesized by self flux technique, as reported in earlier studies~\cite{stali1979magnetization, Yin2022, kletowski2000high, Silva2016}.  Phase purity, composition and structural details were verified via powder XRD at ambient temperature using a PANalytical X'Pert PRO diffractometer. The instrument featured a 1D X'Celerator detector and operated at 40~kV and 30~mA with monochromatic CuK$_{\alpha}$ X-rays. The XRD data was analyzed using FullProf software package ~\cite{RodriguezCarvajal1993}. The single crystal was oriented using the back-reflection Laue diffraction method with a polychromatic X-ray beam from a tungsten (W) source. Magnetization studies as a function of both external magnetic field (up to $\pm 7$~T) and temperature range (2--300~K) were carried out using a commercial SQUID (MPMS3, Quantum Design Inc., USA). The specific heat study was carried out in a PPMS (Quantum Design Inc., USA). 
\subsection{Computational Details}
First principles electronic structure calculations were performed within the framework of density functional theory (DFT) using the projector augmented wave (PAW) method~\cite{kresse1993,kresse1996a,kresse1996b}, as implemented in the Vienna \textit{Ab initio} Simulation Package (VASP). The exchange correlation interactions were treated using the generalized gradient approximation (GGA) in the Perdew Burke Ernzerhof (PBE) form~\cite{perdew1996}, with spin orbit coupling (SOC) included self consistently throughout the calculations. For the nonmagnetic (NM) phase, the Gd $4f$ electrons were treated as core states within a trivalent Gd$^{3+}$ configuration. The calculations employed a plane wave energy cutoff of 220 eV together with a $\Gamma$ centered $15 \times 15 \times 15$ $k$ point mesh. In contrast, the C-type antiferromagnetic (AFM) ground state was modeled using a $2 \times 2 \times 1$ magnetic supercell with a corresponding $9 \times 9 \times 15$ $k$ point grid. In this case, the localized Gd $4f$ electrons were explicitly included, requiring a higher plane wave cutoff energy of 360 eV. After achieving self consistency, the calculated AFM electronic bands were unfolded onto the primitive Brillouin zone to enable direct comparison with the NM electronic structure.
\section{Results and Discussions}
\subsection{XRD and Structural Analysis}
The Rietveld-refined XRD pattern of GdIn$_3$ is presented in Fig.~\ref{fgr:XRD}(a) and the corresponding cubic crystal structure is shown in Fig.~\ref{fgr:XRD}(b). It crystallizes in the cubic AuCu$_3$-type structure (space group: $Pm\bar{3}m$\# 221), in which Gd atoms occupy the corner sites (1$a$, Wyckoff position) and In atoms occupy the face-center sites (3$c$). The backscattered Laue diffraction pattern on (100) is shown in Fig.~\ref{fgr:XRD}(c), and the surface morphology of the as grown crystal is shown in Fig.~\ref{fgr:XRD}(d). Fig.~\ref{fgr:XRD}(e) depicts the Brillouin zone and corresponding high-symmetry points for the simple cubic crystal structure. 
\subsection{Electronic Band Structure}
Fig.~\ref{fig:BandStructure}(a) shows the calculated electronic band structure and atom-resolved density of states (DOS) in the NM phase along the high symmetry directions of the Brillouin zone. Several highly dispersive bands cross the Fermi level, confirming the metallic and multiband nature of the system. A prominent linear band crossing is observed along the $\Gamma$-X direction near the Fermi level, forming a Dirac like crossing protected by the $C_{4z}$ rotational symmetry. The finite DOS at $E_{\rm F}$ indicates the presence of itinerant carriers that can mediate long range Ruderman-Kittel-Kasuya-Yosida (RKKY) exchange interactions between localized magnetic moments, thereby stabilizing the AFM ground state. Fig.~\ref{fig:BandStructure}~(b) presents the electronic structure and DOS in the AFM phase, where the calculated bands are unfolded into the primitive NM Brillouin zone for direct comparison. The intensity of the blue markers represents the spectral weight of the unfolded bands. Compared to the NM phase, the AFM state exhibits additional folded features, and redistribution of spectral weight arising from magnetic ordering and magnetic unit cell doubling. In the AFM phase, the occupied Gd 4$f$ states appear as a dense, nearly flat manifold within the red boxed region around -4.0 to -5.0 eV accompanied by a sharp DOS peak (Fig.~\ref{fig:BandStructure}~(b)), while weakly dispersive unoccupied Gd 4$f$ states are visible just above EF around +0.3 to +1.0 eV. The emergence of these relatively flat and weakly dispersive Gd 4$f$ bands in the AFM phase highlights the enhanced contribution of localized Gd magnetic moments in the magnetically ordered state. Despite these modifications, several dispersive bands remain near the Fermi level, indicating that the metallic character persists even in the AFM phase. Notably, the Dirac crossing persists even in the AFM phase, indicating the robustness of the symmetry protected band topology against magnetic ordering. However, the exact energy position of the Dirac point can shift due to correlation and hybridization effects involving the localized $f$ electron states. These results demonstrate the coexistence of itinerant Dirac fermions and localized magnetic moments in GdIn$_3$, highlighting the intricate interplay between symmetry protected topology, electronic correlations, and antiferromagnetic order.
%%%%%%%%%%%%%%%%%%%%%%%%%%
\begin{figure}
%\begin{center}
\includegraphics[width=0.45\textwidth]{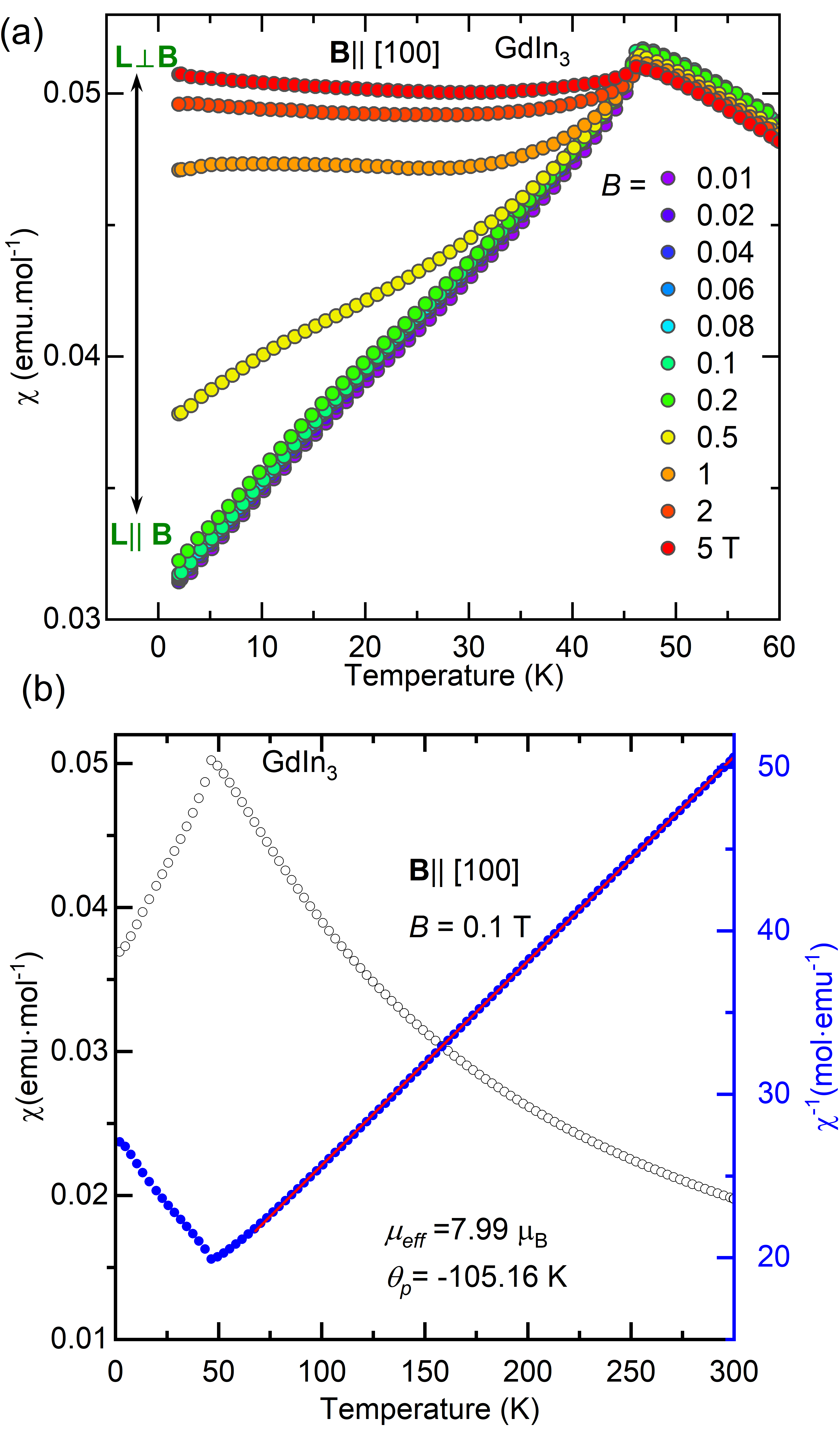}
\caption{(a) Magnetic susceptibility  of GdIn$_3$ at several applied magnetic fields (b) Magnetic susceptibility and inverse susceptibility of GdIn$_3$. The red continious line represents the Curie-Weiss fit.}
\label{fgr:M-T}
%\end{center}
\end{figure}
%%%%%%%%%%%%%%%%%%%%%%%%%%%%%%%%%%
\subsection{DC Magnetization}
%%%%%%%%%%%%%%%%%%%%%%%%%%%%%%%%%%%%%%
\begin{figure*}
\begin{center}
\includegraphics[width=0.9\textwidth]{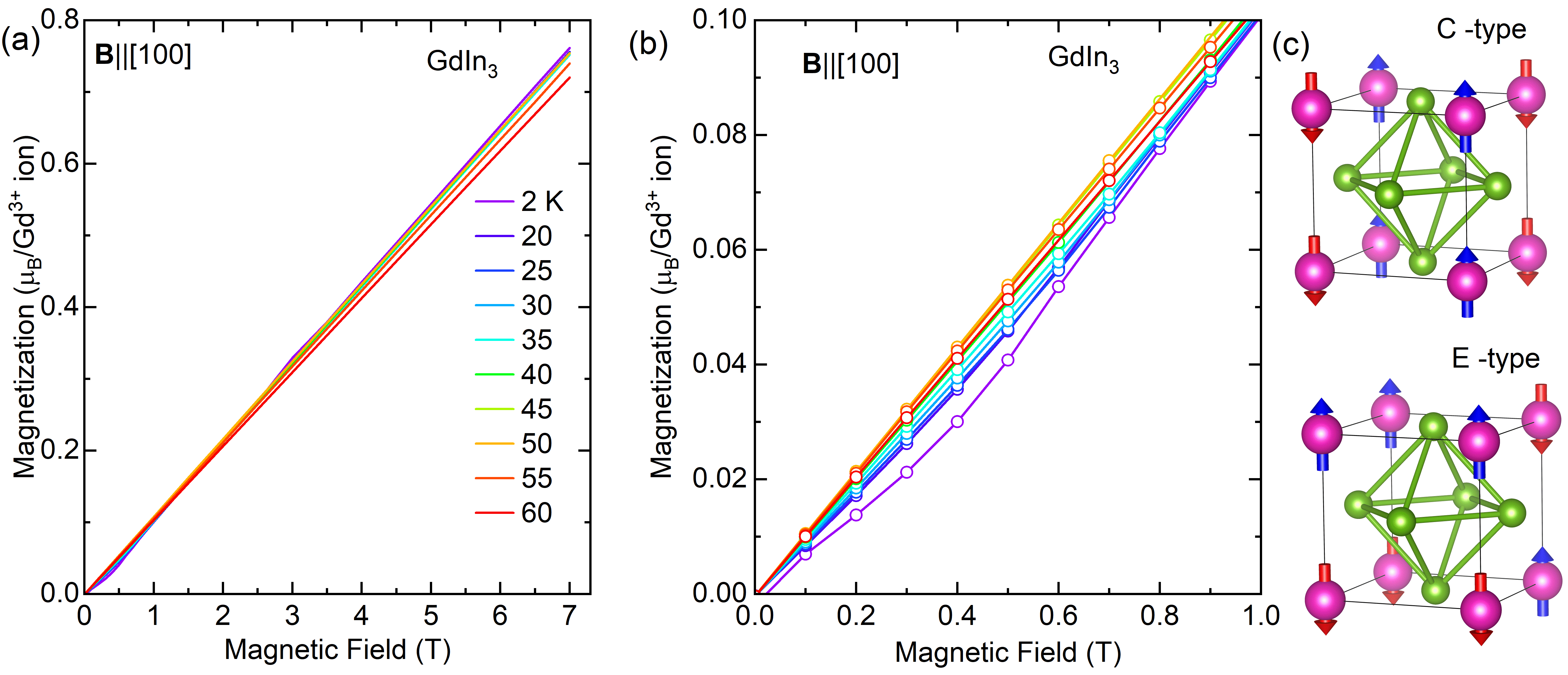}
\caption{(a) Isothermal magnetization with \textbf{B}$\parallel[100]$ crystallographic direction, (b) enlarged version of the isotherms at low field region, (c) possible magnetic structure below and above spin -flop transition at $T=2$~K. }
\label{fgr:MH}
\end{center}
\end{figure*}
%%%%%%%%%%%%%%%%%%%%%%%%%%%%%%%%%%%%%%
Fig.~\ref{fgr:M-T}(a) shows the temperature dependence of the dc magnetic susceptibility $\chi(T)$ of a GdIn$_3$ single crystal measured in applied magnetic fields ranging from 0.01--5~T along the $\mathbf{B} \parallel [100]$ crystallographic direction. At low applied fields (0.01--0.2~T), a sharp cusp-like anomaly is observed near $T \approx 46$~K, consistent with the onset of long-range antiferromagnetic ordering at the N\'{e}el temperature $T_{\rm N}$. 
Remarkably, at high fields ($B \geq 1$~T), the sharp cusp transforms into a nearly temperature-independent plateau at low temperatures, and $\chi(T)$ acquires a value significantly larger than that observed in the low-field ordered state. This qualitative change in the functional form of $\chi(T)$ that from a peaked, strongly temperature-dependent response to a flat, exchange-enhanced plateau which is a hallmark signature of a spin-flop transition involving a rotation of the N\'{e}el vector~\cite{Zhang2022}.

The gradual rather than abrupt crossover between these two regimes, most clearly visible in the intermediate field curves at 0.5--1~T that suggests that the spin-flop transition in GdIn$_3$ is weakly first-order, consistent with the small but finite magnetic anisotropy expected from higher-order spin-orbit mixing or dipolar interactions even in the nominally isotropic $^8S_{7/2}$ state of Gd$^{3+}$~\cite{jensen1991}.

Fig.~\ref{fgr:M-T}(b) shows the temperature dependence of $\chi(T)$ measured under 0.1~T, revealing a well-defined antiferromagnetic transition at $T_{\rm N} = 46$~K driven by RKKY exchange interactions mediated through the conduction electrons. 
 The critical field $B_c^{\prime}$ at which the Gd$^{3+}$ moments reach full 
saturation can be estimated from the relation~\cite{GdBi}

\begin{equation}
B_c^{\prime} = \frac{M_S}{\chi(T_{\rm N})},
\end{equation}

\noindent where $M_S = 7\,\mu_{\rm B}$/Gd$^{3+}$ is the saturation magnetization corresponding to the full $S = 7/2$ moment, and $\chi(T_{\rm N}) = 0.0527$~emu~mol$^{-1}\approx 9 \times 10^{-6}$~Oe$^{-1}$~Gd$^{-1}$ is the susceptibility evaluated at the N\'{e}el temperature. This yields an estimated saturation field of $B_c^{\prime} \approx 78$~T, indicating that full polarization of the Gd$^{3+}$ sublattice requires fields far exceeding those accessible in conventional laboratory measurements. This is consistent with the linear, unsaturated $M(B)$ behavior observed up to 7~T in the present study [\textit{cf}. Fig.~\ref{fgr:MH}(a)]. It is worth noting, however, that a previous high-field study on GdIn$_3$~\cite{kletowski2000high} reported an additional metamagnetic transition near 32~T, at which the magnetization reaches only $\sim 3.5\,\mu_{\rm B}$/Gd$^{3+}$, approximately half the full saturation value, suggesting the presence of intermediate field-induced magnetic phases between the low-field spin-flop state and full polarization that deserve further high-field investigation.
 Curie--Weiss fitting of the inverse susceptibility in the paramagnetic region yields a Weiss temperature $\theta_{\rm CW} = -105.16$~K, confirming dominant antiferromagnetic correlations, and an effective moment $\mu_{\rm eff} = 7.99\,\mu_{\rm B}$/Gd$^{3+}$, in excellent agreement with the free-ion value $g[J(J+1)]^{1/2} = 7.94\,\mu_{\rm B}$ for Gd$^{3+}$ ($J = 7/2$). The ratio $|\theta_{\rm CW}|/T_{\rm N} \approx 2.29$ indicates a considerably high frustration generated due to the competing exchange interactions beyond nearest-neighbor RKKY coupling~\cite{ramirez1994}. 
 
To obtain a quantitative estimate of the magnetic interactions in GdIn$_3$, we employ a minimal Heisenberg model incorporating the exchange interactions,

\begin{equation}
\mathcal{H}= \mathcal{H}_{ex} + D_{\rm eff}\sum_i (S_i^z)^2 - g\mu_B H\sum_i S_i^z ,
\label{eq:Hamiltonian}
\end{equation}

\noindent where $\mathbf{S}_i$ denotes the localized Gd$^{3+}$ moment with spin $S=7/2$. The first term represents the exchange interaction. The second term introduces an effective anisotropy energy scale $D_{\rm eff}$ that accounts for weak anisotropic interactions in the ordered state, whereas the final term represents the Zeeman coupling to an external magnetic field. While a single-ion anisotropy is unexpected for a spin-only ($L=0$) ion, $D_{\rm eff}$ should be understood as an effective parameter capturing the collective contributions of dipolar interactions, anisotropic exchange, and higher-order crystal-field terms~\cite{hutchings1964}.
 
To gain further insight into the magnetic exchange interactions in GdIn$_3$, the experimentally determined N\'eel temperature ($T_{\rm N}$) and Curie--Weiss temperature ($\theta_{\rm CW}$) were analyzed within the molecular-field approximation using a three-neighbor Heisenberg exchange model~\cite{Johnston, Johnston2015, Smart1966,jensen1991}. Although a two-neighbor Heisenberg model with antiferromagnetic $J_1$ and $J_2$ can stabilize C-type antiferromagnetic ordering for $J_2/J_1>1/4$,~\cite{Johnston2015} the corresponding molecular-field expressions impose the constraint $\theta_{\rm CW}=-3T_{\rm N}$,~\cite{Johnston2015} resulting in a fixed frustration parameter $f=|\theta_{\rm CW}/T_{\rm N}|=3$. However, the experimentally determined frustration parameter for GdIn$_3$ is approximately 2.29. This discrepancy suggests that the two-neighbor exchange model is insufficient to simultaneously account for the experimentally observed magnetic structure, N\'eel temperature, and Curie--Weiss temperature within the isotropic molecular-field approximation. Therefore, as a minimal extension of the exchange model, we incorporate the third-nearest-neighbor exchange interaction ($J_3$).

The Gd ions in GdIn$_3$ form a simple-cubic magnetic sublattice with the space group $Pm\bar{3}m$ (No.~221). The magnetic propagation vector $\mathbf{k}=(0,1/2,1/2)$ corresponds to a C-type antiferromagnetic structure, characterized by ferromagnetically aligned spins along one crystallographic direction and antiferromagnetic alignment along the other two directions. To describe the magnetic interactions, the exchange Hamiltonian is written as

\begin{equation}
\mathcal{H}_{ex} =
2\sum_{n=1}^{3} J_n
\sum_{\langle i,j\rangle_n}
\mathbf{S}_i\cdot\mathbf{S}_j,
\end{equation}

\noindent where $J_1$, $J_2$, and $J_3$ denote the nearest-neighbor, next-nearest-neighbor, and third-nearest-neighbor exchange interactions, respectively. Each exchange bond is counted once, and positive (negative) exchange parameters correspond to antiferromagnetic (ferromagnetic) interactions. Although a finite effective anisotropy parameter $D_{\rm eff}$ is included in the spin Hamiltonian to account for the low-energy magnetic excitations, its contribution to the molecular-field expressions for $T_{\rm N}$ and $\theta_{\rm CW}$ is neglected to leading order, assuming that the associated anisotropy energy is small compared with the characteristic exchange-energy scale. It should be emphasized that $D_{\rm eff}$ is not equivalent to the magnon excitation gap, since the latter arises from the interplay between the exchange interactions and the effective magnetic anisotropy. Accordingly, the exchange parameters derived below should be regarded as phenomenological estimates within the isotropic exchange approximation.

Considering the C-type antiferromagnetic arrangement with $\mathbf{k}=(0,1/2,1/2)$, the molecular-field expressions for the N\'eel temperature and Curie--Weiss temperature are given by~($cf.$~Appendix~\ref{app:exchange})

\begin{equation}
T_{\rm N} =
\frac{2S(S+1)}{3k_{\rm B}}
\left(2J_1+4J_2-8J_3\right),
\label{eq:TN_exchange}
\end{equation}

\begin{equation}
\theta_{\rm CW} =
-\frac{2S(S+1)}{3k_{\rm B}}
\left(6J_1+12J_2+8J_3\right),
\label{eq:CW_exchange}
\end{equation}

\noindent where $S=7/2$ is the spin quantum number of Gd$^{3+}$ and $k_{\rm B}$ is the Boltzmann constant. Using the experimentally determined values $T_{\rm N}=46$~K and $\theta_{\rm CW}=-105.16$~K, Eqs.~(\ref{eq:TN_exchange}) and (\ref{eq:CW_exchange}) yields $J_3= -0.09774$~K ($cf.$~Appendix~\ref{app:exchange})

The negative value of $J_3$ indicates a ferromagnetic third-nearest-neighbor exchange interaction under the adopted Hamiltonian convention. In the C-type antiferromagnetic structure, all eight third-nearest-neighbor Gd moments are aligned parallel to one another. Consequently, the ferromagnetic $J_3$ interaction energetically favors these parallel spin correlations and contributes to the stabilization of the observed C-type magnetic configuration. In contrast, positive values of $J_1$ and $J_2$ correspond to antiferromagnetic exchange interactions. These interactions favor antiparallel spin correlations between neighboring Gd moments and compete with the ferromagnetic third-neighbor coupling.

Within the present model, the condition for the C-type configuration to be energetically favored over the G-type antiferromagnetic configuration is (see Appendix~\ref{app:exchange})

\begin{equation}
J_1-4J_2+4J_3<0.
\end{equation}

Substituting the estimated value of $J_3$ and the relationship between $J_1$ and $J_2$ gives

\begin{equation}
\frac{J_2}{k_{\rm B}}>0.23475~{\rm K}.
\end{equation}

If both $J_1$ and $J_2$ are assumed to be positive, the corresponding exchange parameters satisfy

\begin{equation}
0.23475 ~{\rm K}<
\frac{J_2}{k_{\rm B}}
<0.89976~{\rm K},
\end{equation}

\noindent with

\begin{equation}
\frac{J_1}{k_{\rm B}}
=
1.79952~{\rm K}-2\frac{J_2}{k_{\rm B}}.
\end{equation}

These results indicate that a combination of antiferromagnetic nearest- and next-nearest-neighbor interactions and ferromagnetic third-nearest-neighbor exchange is compatible with the experimentally observed C-type antiferromagnetic structure of GdIn$_3$. In particular, the ferromagnetic third-neighbor interaction lowers the energy of the C-type configuration relative to competing antiferromagnetic arrangements.

It should be emphasized that the two experimentally determined temperatures provide only two independent constraints on the three exchange parameters. Therefore, although $J_3$ and the combination $J_1+2J_2$ can be estimated within the present
molecular-field model, the individual values of $J_1$ and $J_2$ cannot be uniquely determined without additional experimental or theoretical constraints. Nevertheless, the estimated exchange parameters provide a consistent phenomenological description of the competing magnetic interactions associated with the C-type antiferromagnetic ordering in GdIn$_3$.
%%%%%%%%%%%%%%%%%%%%%%%%%%%%%%%%%%%%%
\begin{figure}
	\centering
	\includegraphics[width=\linewidth]{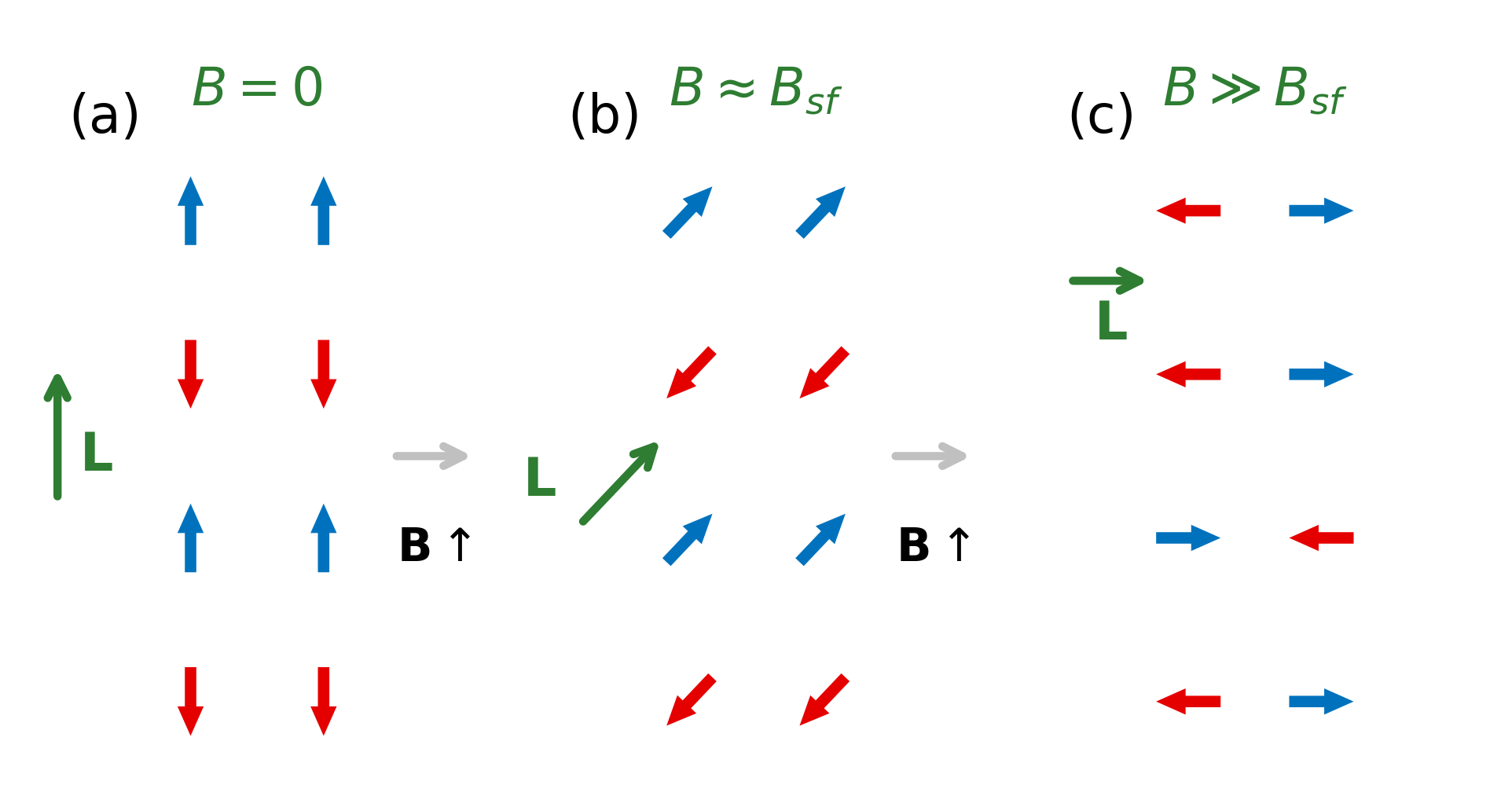}
	\caption{Cartoon of the N\'{e}el vector  (\textbf{L}) rotation from C-type to E-type AFM transition. (a)FM+AFM layers with C-type AFM structure, (b) spin--flop transition, and (c) high-field region where $B >> B_{\rm sf}$, with hypothetical E-type magnetic structure.}
	\label{fig:Neel}
\end{figure}

%%%%%%%%%%%%%%%%%%%%%%%%%%%%%%%%%%%%
The isothermal magnetization $M(B)$ measured along $\mathbf{B} \parallel [100]$ at  selected temperatures between 2 and 60~K [Fig.~\ref{fgr:MH}(a)] increases linearly  with field throughout the entire field range without reaching saturation for magnetic fields up to 7~T,  consistent with the antiferromagnetically ordered state in which the Zeeman energy  remains below the exchange energy.  A systematic softening of the slope $dM/dB$ with increasing  temperature reflects the weakening of the antiferromagnetic order parameter as $T_{\rm N}$ is approached from below.

The enlarged low-field magnetization [Fig.~\ref{fgr:MH}(b)] reveals a clear anomaly at  $T = 2$~K near $B_{\rm sf} \approx 0.4$--$0.5$~T, manifested as a kink in  $M(B)$ (open circles). This feature, which smears out progressively with increasing  temperature and vanishes above $T_{\rm N}$, is the direct field-sweep signature of the  spin-flop transition identified in the susceptibility measurements above. The  coincidence of the susceptibility crossover field and the $M(B)$ kink field provides  mutually consistent and compelling evidence for a field-induced N\'{e}el vector  rotation in GdIn$_3$.

 In the zero- or low-field ordered state, the Gd$^{3+}$ moments adopt a C-type antiferromagnetic arrangement~\cite{Malachias2008}. Above $B_{\rm sf}$, the observed magnetization behavior is consistent with a field-induced rotation of the N\'eel vector towards a direction perpendicular to the applied magnetic field. In a conventional spin-flop transition, the magnetic propagation vector remains unchanged, while the orientation of the antiferromagnetic sublattice moments rotates with respect to the applied magnetic field~\cite{Bogdanov,nagamiya1955}. However, such a rearrangement could, in principle, stabilize an alternative magnetic configuration, including an E-type-like antiferromagnetic arrangement, as schematically illustrated in Fig.~\ref{fig:Neel}. Although the observed anomalies in the magnetic susceptibility and isothermal magnetization are consistent with a field-induced reorientation of the antiferromagnetic sublattice moments, the present bulk magnetization measurements do not allow us to distinguish unambiguously between a conventional spin-flopped C-type state and a more complex field-induced magnetic configuration. Therefore, the proposed E-type-like arrangement should be regarded as a possible magnetic configuration rather than an experimentally established magnetic structure. Definitive identification of the field-induced magnetic structure requires microscopic investigations, such as field-dependent neutron diffraction or resonant magnetic X-ray scattering. However, neutron diffraction measurements on natural Gd-containing compounds remain experimentally challenging owing to the large neutron absorption cross section of natural Gd.

It is worth noting that, despite the observation of a spin-flop transition and the proposed C-type to E-type antiferromagnetic structure evolution, GdIn$_3$ does not qualify as an altermagnet candidate. Altermagnetism requires that the two antiferromagnetically coupled sublattices are related by a crystal rotation symmetry rather than by inversion or translation, giving rise to momentum-dependent spin splitting of the electronic bands in the absence of net magnetization~\cite{smejkal2022a, smejkal2022b}. In GdIn$_3$, however, all Gd$^{3+}$ ions occupy crystallographically equivalent corner sites (Wyckoff position: $1a$) of the cubic AuCu$_3$-type structure (space group $Pm\bar{3}m$), and are therefore related by pure translation symmetry. Consequently, the two magnetic sublattices are symmetry-equivalent by lattice translation alone, and no rotational symmetry connecting spin-up and spin-down sites exists. This rules out the symmetry conditions necessary for altermagnetism and fully consistent with a conventional type-II antiferromagnet in which Kramers degeneracy is preserved at all $\mathbf{k}$ points~\cite{smejkal2022a}. Thus, we have not performed additional spin-polarized DFT calculations.

Importantly, the coexistence of competing C-type and E-type antiferromagnetic phases in  the vicinity of the spin-flop transition field, combined with the inherent exchange frustration of the cubic lattice, creates conditions potentially favorable for the  nucleation of topologically non-trivial spin textures. In particular, the transition  region near $B_{\rm sf}$, where the free energies of the two magnetic structures are  nearly degenerate, and provides a fertile ground for the stabilization of magnetic  skyrmions~\cite{bogdanov1994,muhlbauer2009,nagaosa2013, Gourav}. Skyrmions in  antiferromagnets (antiferromagnetic skyrmions) have been theoretically predicted to  emerge at the boundary between competing magnetic phases~\cite{barker2016,zhang2016}  and have been experimentally observed in centrosymmetric  systems~\cite{kurumaji2019,hirschberger2019}. Although bulk inversion symmetry in the  cubic $Pm\bar{3}m$ structure of GdIn$_3$ nominally suppresses the Dzyaloshinskii--Moriya  interaction (DMI) that typically stabilizes N\'{e}el-type skyrmions~\cite{dzyaloshinskii1958, moriya1960}, frustration-driven skyrmions stabilized by competing exchange interactions  alone, without requiring DMI, have recently been demonstrated~\cite{okubo2012, leonov2015, hayami2021}. The RKKY interaction in  GdIn$_3$, which oscillates in sign and magnitude with distance, naturally generates  such competing ferromagnetic and antiferromagnetic exchange terms on different neighbor  shells, providing a microscopic mechanism for frustration-induced skyrmion nucleation~\cite{hayami2021, ozawa2017}. We therefore propose that the field--temperature  region in the vicinity of $B_{\rm sf}$ and below $T_{\rm N}$ warrants further  investigation by Lorentz transmission electron microscopy, small-angle neutron  scattering, or topological Hall effect measurements, which are the definitive  experimental probes for skyrmion phases~\cite{nagaosa2013,muhlbauer2009}.
%%%%%%%%%%%%%%%%%%%%%%%%%%%%%%%%%%%%%%%%%%%
\begin{figure*}
    \centering
    \includegraphics[width=1\linewidth]{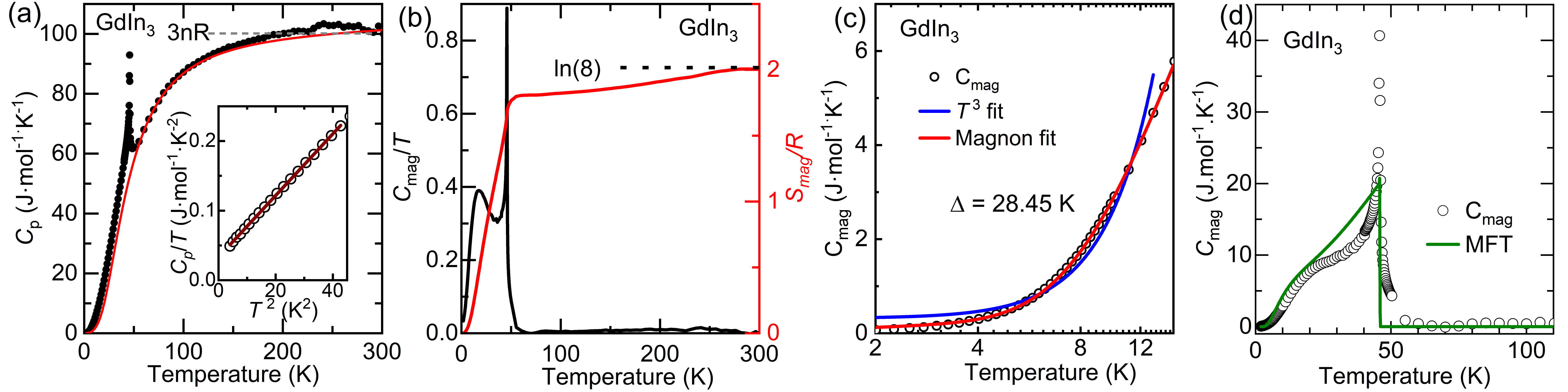}
    \caption{(a) $C_p(T)$ measured at $B=0$ (black scattered circles) and  fitting with eqn.~\ref{eqn:HC4} (red line). The inset shows linear fitting in the low temperature region using eq.~\ref{eq:gamma} (b) Extracted $C_{mag}/T$(left-axis) and $S_{mag}/R$ (right-axis), (c) $C_{mag}$ along with the magnon gap (eq.~\ref{eq:magnon}) and $T^3$ fit, and (d) $C_{mag}$ and simulated pattern using the mean field theory.}
    \label{fig:Cp}
\end{figure*}
%%%%%%%%%%%%%%%%%%%%%%%%%%%%%%%%%%%%%%%%%%%%%%
\subsection{Heat Capacity}

The specific heat measured under zero magnetic field provides direct insight into the bulk magnetic ordering of GdIn$_3$. A pronounced $\lambda$-type anomaly appears in the heat capacity curve at 46~K [Fig.~\ref{fig:Cp}], marking the bulk antiferromagnetic phase transition in excellent agreement with the magnetization measurements. In the paramagnetic state, the total heat capacity of a metallic solid is generally expressed as~\cite{gopal1966}

\begin{equation}
C_p = \gamma T + C_\text{lattice},
\end{equation}

\noindent where the first term represents the electronic contribution characterized by the Sommerfeld coefficient $\gamma$, and the second term accounts for the phonon (lattice) contribution. In order to account for the entropy estimation, we have estimated the magnetic part of the heat capacity $C_{\rm mag}$ by subtracting the phonon contribution.  To estimate the phonon contribution we have employed the conventional Debye and Einstein models. The lattice contribution may be described within the Einstein approximation~\cite{einstein1907} as

\begin{equation}
C_{\rm E} = \sum_{N} \frac{3N_{\rm E} R x^2 e^x}{(e^x - 1)^2},
\end{equation}

\noindent where $N_{\rm E}$ denotes the number of Einstein oscillators, $x = \theta_{\rm E}/T$, and $\theta_{\rm E}$ is the Einstein temperature. While this model captures the quantized nature of lattice vibrations, it typically fails to reproduce the low-temperature heat capacity of crystalline solids accurately~\cite{kittel2005}. A more widely adopted approach is the Debye model~\cite{debye1912}, given by

\begin{equation}
C_{\rm D} = 9N_{\rm D} R \left(\frac{T}{\theta_{\rm D}}\right)^3
\int_0^{\theta_{\rm D}/T}
\frac{x^4 e^x}{(e^x - 1)^2}\, dx,
\end{equation}

\noindent where $N_{\rm D}$ is the number of Debye oscillators, $x = \theta_{\rm D}/T$, and $\theta_{\rm D}$ is the Debye temperature. The Debye model generally provides a superior description of the experimental low-temperature heat capacity compared to the Einstein model; however, it becomes inadequate for temperatures significantly below $\theta_{\rm D}/50$ and above $\theta_{\rm D}/10$~\cite{tari2003}. Since neither model alone adequately reproduces the heat capacity behavior over the full temperature range, a combined Einstein--Debye approach is employed~\cite{bouvier1991,lorenz2005}, expressed as

\begin{equation}
C_p = \gamma T + m C_{\rm D}(T) + (1-m)C_{\rm E}(T),
\label{eqn:HC4}
\end{equation}

\noindent where $m$ defines the relative weight of each contribution. A satisfactory description of the data in the paramagnetic region is achieved with approximately 75\% Debye-type ($\theta_{\rm D} \sim 170$~K) and 25\% Einstein-type ($\theta_{\rm E} \sim 150$~K) contributions. The fitting yields the Sommerfeld coefficient $\gamma$ of $19.18 \text{ mJ}\cdot\text{mol}^{-1}\cdot\text{K}^{-2}$. The magnetic contribution to the heat capacity, $C_\text{mag}$, is extracted by subtracting the fitted phonon and electronic background from the total measured $C_p$. The associated magnetic entropy is evaluated as

\begin{equation}
S_{\rm mag} = \int_{0}^{T} \frac{C_\text{mag}}{T}\, dT
\end{equation}

\noindent When all rare-earth ions participate in the magnetic ordering, $S_\text{mag}$ is expected to reach the theoretical value $R\ln(2J+1)$, where $J$ is the total angular momentum quantum number of the corresponding rare-earth ion~\cite{jensen1991}. For GdIn$_3$, with $J = S = 7/2$ and $L = 0$, the theoretical limit is $R\ln 8$. Our 
estimated value of $S_\text{mag}$ approaches $R\ln 8$, confirming full participation of all Gd$^{3+}$ moments in the magnetic ordering and the complete lifting of the $^8S_{7/2}$ spin degeneracy.

Although the compound orders antiferromagnetically at $\sim45$~K, for a more quantitative analysis, the low-temperature specific heat data are fitted using the standard relation~\cite{tari2003,kittel2005}
\begin{equation}
C_p(T) = \gamma T + \beta T^3,
\label{eq:gamma}
\end{equation}

\noindent where $\gamma$ is the electronic Sommerfeld coefficient and $\beta$ is the coefficient of the Debye $T^3$ phonon term. From the linear fit of $C_p/T$ versus $T^2$, we obtain $\gamma = 33.18$~mJ~mol$^{-1}$~K$^{-2}$ and 
$\beta = 4.4$~mJ~mol$^{-1}$~K$^{-4}$. The Debye temperature is estimated using the standard relation~\cite{debye1912}

\begin{equation}
\theta_{\rm D} = \left(\frac{12\pi^4 n R}{5\beta}\right)^{1/3},
\end{equation}

\noindent where $n = 4$ is the number of atoms per formula unit and $R = 8.314$~J~mol$^{-1}$~K$^{-1}$ is the universal gas constant, yielding $\theta_{\rm D} = 121$~K. The deviations of the simple Debye model from the measured heat capacity at higher temperatures are attributed to optical phonon contributions and anharmonic effects not captured within the harmonic Debye approximation~\cite{grimvall1999}. 

Within the framework of mean-field theory (MFT), the discontinuity in the magnetic specific heat at the Néel temperature $T_{\text{N}}$ for a general spin $S$ is expressed as~\cite{buschow2005concise,maurya2013anisotropic}:
\begin{equation}
   \Delta C_{\text{mag}}(T_{\text{N}}) = 2.5 R \left[ \frac{(2S + 1)^2 - 1}{(2S + 1)^2 + 1} \right] 
\end{equation}

\noindent where $R$ denotes the gas constant. For a spin $S = 7/2$ system, this simplifies to $\Delta C_{\text{mag}}(T_{\text{N}}) = 2.423 R \approx 20.15 \text{ J mol}^{-1}\text{K}^{-1}$. In this compound, the specific heat jump ($\Delta C_{\text{mag}}$) associated with the magnetic ordering transition is markedly higher than the value predicted by MFT. The additional contribution to the jump likely arises from strong magnetovolume coupling (e.g., spontaneous magnetostriction) occurring near the transition temperature, which requires further targeted investigation.

%%%%%%%%%%%%%%%%%%%%%%%%%%%%
The low-temperature behavior of $C_{\rm mag}$ provides further insight into the nature of magnetic excitations in GdIn$_3$. The presence of competing RKKY exchange interactions of different ranges introduces magnetic frustration through the coexistence of multiple exchange constants $J_i$ acting on different neighbor shells~\cite{jensen1991,nagamiya1955}. In a magnetically frustrated system, the redistribution of spectral weight in the spin excitation spectrum can open a gap $\Delta$ in the magnon dispersion even in the absence of single-ion  anisotropy~\cite{rastelli1979,zhitomirsky2013}.

For a three-dimensional magnet, the low-energy magnon dispersion takes qualitatively different forms depending on the nature of the magnetic order and the presence or absence of a gap~\cite{boothroyd2020principles, rastelli1979, bloch1930, coey2010magnetism, magnon4}:

\begin{equation}
E(\mathbf{k}) =
\begin{cases}
\mathcal{D}k^2              & \text{gapless FM,}  \\
\mathcal{C}k                & \text{gapless AFM,} \\
\Delta + \mathcal{D}k^2     & \text{gapped FM/AFM,}
\end{cases}
\label{eq:dispersion}
\end{equation}

\noindent where $\mathcal{D}$, and $\mathcal{C}$ are the constants related to the spin-wave stiffness, and $\Delta$ is the magnon gap energy. Each dispersion relation imprints a characteristic temperature dependence on $C_{\rm mag}$~\cite{magnon1,magnon2,magnon3,magnon4}:

\begin{equation}
C_{\rm mag} = \gamma T + \beta_m\, T^{n}\, e^{-\Delta/T},
\label{eq:magnon}
\end{equation}

\noindent where $\gamma T$ is the residual electronic contribution, $\beta_m$ is a fitting parameter proportional to the magnon density of states, and the exponent $n = 3/2,\; 3,$ and $-1/2$ for the gapless FM, gapless AFM, and gapped cases, respectively~\cite{rastelli1979, zhitomirsky2013}. Fig.~\ref{fig:Cp}(c) shows the low-temperature $C_{\rm mag}$ data fitted with Eq.~\ref{eq:magnon} for $n = 3$ (gapless AFM) and $n = -1/2$ (gapped). The fit with $n = -1/2$ describes the experimental data well over the entire low-temperature range, confirming the gapped nature of the spin-wave spectrum and ruling out a gapless antiferromagnetic magnon spectrum in GdIn$_3$.

The fitting yields a magnon gap $\Delta = 28.45$~K ($\approx 2.45$~meV), far exceeding the contribution expected from dipolar interactions alone ($\sim 0.1$~K~\cite{jensen1991}), and comparable to the characteristic magnetic energy scale $k_{\rm B}T_{\rm N} \approx 3.96$~meV. The ratio $\Delta/T_{\rm N} \approx 0.62$ places GdIn$_3$ in the moderately gapped regime, consistent with the degree of frustration inferred from $|\theta_{\rm CW}|/T_{\rm N} \approx 2.29$. The magnon gap $\Delta$ also sets a critical field scale above which the gap can  be overcome by the Zeeman energy. From the magnon softening condition~\cite{boothroyd2020principles} 
$\hbar\omega^-_{\mathbf{k}=0} = \Delta - g\mu_B B^c = 0$, the critical field required to close the gap is $B^c = \frac{\Delta}{g\mu_{\rm B}} \approx 21.18~\text{T}$. Remarkably, a previous high-field magnetization study on GdIn$_3$ reported a strong metamagnetic transition near 32~T~\cite{kletowski2000high}, in close agreement with $B^c$ estimated from above relation. This  quantitative consistency between the magnon gap extracted from the low-temperature heat capacity and the metamagnetic transition field observed in high-field magnetometry provides independent experimental validation of the magnon gap $\Delta = 28.45$~K.

It is important to note, however, that the isotropic Heisenberg Hamiltonian of Eq.~(\ref{eq:Hamiltonian}) preserves continuous spin-rotational symmetry, and the magnetically ordered state is therefore expected to support gapless Goldstone excitations at the ordering wavevector~\cite{anderson1952}. Consequently, the finite gap inferred from the heat capacity data cannot be attributed solely to the isotropic exchange interactions $J_n$s. Instead, it points to the presence of weak symmetry-breaking interactions in the ordered state — such as dipolar coupling, anisotropic exchange, or higher-order crystal-field effects — that lift the Goldstone mode degeneracy. This interpretation is fully consistent with the electronic configuration of Gd$^{3+}$ ($4f^7$, $L = 0$), for which first-order CEF effects are absent and the magnetocrystalline anisotropy is intrinsically weak~\cite{jensen1991,boutron1973}. Within this picture, the exchange parameters $J_1$ and $J_2$ govern the magnetic ordering temperature and the overall energy scale of the spin system, while the magnon gap $\Delta$ characterizes the smaller residual anisotropic interactions that control the low-energy spin dynamics in the ordered state.

Fig.~\ref{fig:Cp}(d) shows a simulation of $C_\text{mag}$ within mean-field theory  (MFT). In the Weiss molecular field approximation for a Heisenberg antiferromagnet, the reduced zero-field ordered moment $\bar{\mu}_0$ satisfies the self-consistent equation~\cite{blundell2001, Johnston}

\begin{equation}
\bar{\mu}_0 = B_S(y_0),
\label{eq1}
\end{equation}

\noindent where $B_S(y)$ is the Brillouin function

\begin{equation}
B_S(y) = \frac{1}{2S}\left[(2S+1)\coth\!\left(\frac{(2S+1)y}{2}\right)
- \coth\!\left(\frac{y}{2}\right)\right],
\label{eqB}
\end{equation}

\noindent and $y_0$ is the self-consistency parameter defined as

\begin{equation}
y_0 = \frac{3\bar{\mu}_0}{(S+1)t},
\label{eq2}
\end{equation}

\noindent with $t = T/T_{\rm N}$ the reduced temperature and $S = 7/2$ for Gd$^{3+}$. The magnetic contribution to the heat capacity within MFT is then given by~\cite{Johnston}

\begin{equation}
\frac{C_\text{mag}(t)}{R} =
\frac{3S\,\bar{\mu}_0^2(t)}{(S+1)\,t
\left[\dfrac{(S+1)\,t}{3B_S^{\prime}(y_0)} - 1\right]},
\label{eq6}
\end{equation}

\noindent where $B_S^{\prime}(y_0) = dB_S/dy\big|_{y=y_0}$ is the derivative of the Brillouin function evaluated at $y_0$. Eq.~\ref{eq6} is solved iteratively using $S$ and $T_{\rm N}$ as the only input parameters. The resulting MFT curve reproduces the overall shape of the experimental $C_\text{mag}$ anomaly at $T_{\rm N}$ satisfactorily, confirming that the magnetic ordering in GdIn$_3$ is well described within a mean-field RKKY exchange framework~\cite{jensen1991, Johnston}.

\section{Summary}

In summary, high-quality GdIn$_3$ single crystals were successfully grown using the In-flux method, and their structural, magnetic, thermodynamic, and electronic properties were systematically investigated. GdIn$_3$ crystallizes in the cubic AuCu$_3$-type structure and exhibits long-range antiferromagnetic ordering at $T_{\rm N}\approx46$~K.

The magnetic susceptibility was analyzed within a molecular-field framework incorporating nearest-, next-nearest-, and third-nearest-neighbor exchange interactions. The analysis yields a ferromagnetic third-nearest-neighbor exchange parameter of $J_3=-0.00842$~meV and the constraint $J_1+2J_2=0.15507$~meV. Assuming antiferromagnetic $J_1$ and $J_2$, the resulting exchange-parameter regime is compatible with the experimentally reported C-type antiferromagnetic structure characterized by the magnetic propagation vector $\mathbf{k}=(0,1/2,1/2)$.

Isothermal magnetization measurements reveal a low-field magnetic anomaly near 0.5~T, consistent with a spin-flop-like reorientation of the antiferromagnetic sublattice moments. However, the microscopic magnetic structure above this transition requires further experimental investigation.

Specific heat measurements confirm the bulk magnetic transition and recover the magnetic entropy expected for the $S=7/2$ multiplet of Gd$^{3+}$. The Sommerfeld coefficients obtained from the Debye--Einstein and low-temperature analyses are 19.18 and 33.18~mJ\,mol$^{-1}$\,K$^{-2}$, respectively. %The difference between these values may reflect magnetic contributions and uncertainties in the estimation of the nonmagnetic heat capacity.

The low-temperature magnetic specific heat deviates from the conventional gapless antiferromagnetic $T^3$ behavior and is better described by an activated magnon contribution with an estimated excitation gap of $\Delta/k_{\rm B}\approx28.45$~K ($\Delta\approx2.45$~meV). The inferred gap is discussed in terms of the interplay between competing exchange interactions and finite effective magnetic anisotropy.

First-principles electronic structure calculations reveal a multiband metallic electronic structure with itinerant states at the Fermi level and localized Gd $4f$ states, consistent with an indirect exchange-mediated magnetic ground state.

Overall, GdIn$_3$ provides a useful platform for investigating competing exchange interactions, effective magnetic anisotropy, field-induced magnetic reorientation, and low-energy magnetic excitations in cubic rare-earth intermetallic compounds.

\appendix

\section{Molecular-field analysis of the exchange interactions}
\label{app:exchange}

Within the molecular-field approximation, the Curie--Weiss temperature is determined by the sum of the exchange interactions surrounding a magnetic ion~\cite{Johnston2015, jensen1991}:

\begin{equation}
\theta_{\rm CW}
=
-\frac{2S(S+1)}{3k_{\rm B}}
\sum_{n=1}^{3}z_nJ_n.
\label{eq:A2}
\end{equation}

The magnetic ordering temperature depends on the Fourier transform of the exchange interactions evaluated at the ordering propagation vector $\mathbf{k}$:~\cite{Johnston2015}

\begin{equation}
T_{\rm N}
=
-\frac{2S(S+1)}{3k_{\rm B}}
\sum_{n=1}^{3}
z_n\gamma_n(\mathbf{k})J_n,
\label{eq:A3}
\end{equation}

\noindent where

\begin{equation}
\gamma_n(\mathbf{k})
=
\frac{1}{z_n}
\sum_{\boldsymbol{\delta}_n}
\cos\left(2\pi\mathbf{k}\cdot
\boldsymbol{\delta}_n\right).
\label{eq:A4}
\end{equation}

The vectors $\boldsymbol{\delta}_n$ specify the positions of the neighboring Gd ions relative to a reference Gd ion in fractional lattice coordinates. For a collinear magnetic structure, the magnetic structure factor can equivalently be expressed as

\begin{equation}
\gamma_n
=
\frac{N_n^{\parallel}
-N_n^{\rm anti}}{z_n},
\label{eq:A5}
\end{equation}

where $N_n^{\parallel}$ and $N_n^{\rm anti}$ represent the numbers of parallel and antiparallel magnetic moments in the $n$th-neighbor shell.

The Gd ions in GdIn$_3$ occupy a simple-cubic magnetic sublattice. The first three coordination shells contain 6, 12, and 8 neighbors, respectively. The corresponding displacement vectors, expressed in units of the cubic lattice parameter $a$, are

\begin{equation}
\begin{aligned}
\boldsymbol{\delta}_1
&=(\pm1,0,0),(0,\pm1,0),(0,0,\pm1),\\
\boldsymbol{\delta}_2
&=(\pm1,\pm1,0),(\pm1,0,\pm1),
(0,\pm1,\pm1),\\
\boldsymbol{\delta}_3
&=(\pm1,\pm1,\pm1).
\end{aligned}
\label{eq:neighbor_vectors}
\end{equation}

For the C-type antiferromagnetic propagation vector $\mathbf{k}=(0,1/2,1/2)$, the relative magnetic phase between a reference Gd moment and a neighboring moment is $\phi_n=2\pi\mathbf{k}\cdot\boldsymbol{\delta}_n$.

For the nearest-neighbor shell, two Gd moments along the $a$ direction are parallel, whereas four moments along the $b$ and $c$ directions are antiparallel. Therefore,

\begin{equation}
\gamma_1
=
\frac{2-4}{6}
=-\frac{1}{3}.
\label{eq:A8}
\end{equation}

For the next-nearest-neighbor shell, four moments are parallel and eight are antiparallel, giving

\begin{equation}
\gamma_2
=
\frac{4-8}{12}
=-\frac{1}{3}.
\label{eq:A9}
\end{equation}

For the third-nearest-neighbor shell, all eight Gd moments are parallel to the reference moment. Consequently,

\begin{equation}
\gamma_3
=
\frac{8-0}{8}
=1.
\label{eq:A10}
\end{equation}

Thus, the coordination numbers and magnetic structure factors are

\begin{equation}
\begin{aligned}
z_1&=6, & \gamma_1&=-1/3,\\
z_2&=12,& \gamma_2&=-1/3,\\
z_3&=8, & \gamma_3&=1.
\end{aligned}
\label{eq:A11}
\end{equation}

Substituting Eq.~(\ref{eq:A11}) into the general molecular-field expression for the N\'eel temperature gives

\begin{equation}
T_{\rm N}
=
-\frac{2S(S+1)}{3k_{\rm B}}
\left(
-2J_1-4J_2+8J_3
\right).
\label{eq:A12}
\end{equation}

Hence,

\begin{equation}
T_{\rm N}
=
\frac{2S(S+1)}{3k_{\rm B}}
\left(
2J_1+4J_2-8J_3
\right).
\label{eq:A13}
\end{equation}

Similarly, the Curie--Weiss temperature is

\begin{equation}
\theta_{\rm CW}
=
-\frac{2S(S+1)}{3k_{\rm B}}
\left(
6J_1+12J_2+8J_3
\right).
\label{eq:A14}
\end{equation}

Considering
$S=7/2$ for Gd$^{3+}$ and introducing the exchange parameters in temperature units, $j_n=J_n/k_{\rm B}$, Eqs.~(\ref{eq:A13}) and (\ref{eq:A14}) become

\begin{equation}
T_{\rm N}
=
10.5(2j_1+4j_2-8j_3),
\label{eq:A16}
\end{equation}

\begin{equation}
\theta_{\rm CW}
=
-10.5(6j_1+12j_2+8j_3).
\label{eq:A17}
\end{equation}

Using the experimentally determined values $T_{\rm N}=46$~K and $\theta_{\rm CW}=-105.16$~K gives

\begin{equation}
2j_1+4j_2-8j_3
=
4.380952,
\label{eq:A18}
\end{equation}

and

\begin{equation}
6j_1+12j_2+8j_3
=
10.015238.
\label{eq:A19}
\end{equation}

 Eq.~(\ref{eq:A18}) and Eq.~(\ref{eq:A19}) can
eliminates $j_1$ and $j_2$, and extract the value of $j_3= -0.097738$~K, i.e., $J_3= -0.00842$~meV.

Substituting $j_3=-0.097738$~K into
Eq.~(\ref{eq:A18}) yields

\begin{equation}
j_1+2j_2=1.799524~{\rm K}
\label{eq:A27}
\end{equation}

Equivalently,

\begin{equation}
J_1+2J_2=0.15507~{\rm meV}
\label{eq:A28}
\end{equation}

\section{Condition for C-type ground state}
\label{app:comparision}
The classical exchange energy of a magnetic configuration with propagation vector $\mathbf{q}$ is determined by the Fourier transform of the exchange interactions, 
\begin{equation}
J(\mathbf{q})
=
\sum_{n=1}^{3}J_n
\sum_{\boldsymbol{\delta}_n}
\cos(\mathbf{q}\cdot
\boldsymbol{\delta}_n).
\label{eq:A30}
\end{equation}

For the C-type antiferromagnetic structure, $\mathbf{q}=(0,\pi/a,\pi/a)$, giving

\begin{equation}
J_{\rm C}
=
-2J_1-4J_2+8J_3.
\label{eq:A32}
\end{equation}

\noindent as discussed elaborately in eq.~\ref{eq:A12}. Similarly, for the G-type antiferromagnetic structure, $\mathbf{q}=(\pi/a,\pi/a,\pi/a)$, the exchange contribution is

\begin{equation}
J_{\rm G}
=
-6J_1+12J_2-8J_3.
\label{eq:A33}
\end{equation}

The C-type configuration is energetically favored over the G-type configuration when

\begin{equation}
J_{\rm C}<J_{\rm G}.
\label{eq:A34}
\end{equation}

Substitution of Eqs.~(\ref{eq:A32}) and (\ref{eq:A33}) gives

\begin{equation}
J_1-4J_2+4J_3<0.
\label{eq:A35}
\end{equation}

Using $j_3=-0.097738$~K and $j_1=1.799524-2j_2$, one obtains

\begin{equation}
1.799524-6j_2-0.390952<0,
\label{eq:A36}
\end{equation}

\noindent which yields

\begin{equation}
\frac{J_2}{k_{\rm B}}>0.23476~{\rm K}
\label{eq:A37}
\end{equation}

If $J_1>0$ and $J_2>0$ are additionally assumed, the allowed interval is

\begin{equation}
0.23476{\rm K}<
\frac{J_2}{k_{\rm B}}
<0.89976~{\rm K}.
\label{eq:A38}
\end{equation}

Within this interval, the fitted exchange parameters are compatible with the C-type antiferromagnetic ground state of the isotropic three-neighbor simple-cubic model.

\section*{Acknowledgment}
We acknowledge the support of the Department of Atomic Energy, Government of India, under Project Identification No. RTI 4015 and RTI 4016.\\
During the preparation of this manuscript, the authors used ChatGPT (OpenAI, GPT-6) to assist with language editing, grammar correction, and improvement of scientific writing and clarity. The authors reviewed, validated, and critically assessed all AI-assisted outputs and take full responsibility for the content of the manuscript.


%\bibliography{ref.bib}

\end{document}